\documentclass[conference]{IEEEtran}
\IEEEoverridecommandlockouts

\usepackage{cite}
\usepackage{amsmath,amssymb,amsfonts}
\usepackage{algorithm}
\usepackage{algorithmic}
\usepackage{graphicx}
\usepackage{textcomp}
\usepackage{xcolor}
\usepackage{booktabs}
\usepackage{url}

\begin{document}

\title{Scenario-Adaptive Power Allocation for\\ Channel-Charting-Based Secure Cell-Free MIMO}

\author{
Muhammad Iqbal$^{1}$ (\textit{Member, IEEE}), Tabinda Ashraf$^{1}$, Ali Hassan Sodhro$^{2}$,\\
Mohaned Adel Alamer$^{3}$, Ayaz Ahmad$^{3}$ (\textit{Senior Member, IEEE}), Adel Aldalbahi$^{3}$ (\textit{Member, IEEE}), Jen-Yi Pan$^{1}$\\
$^{1}$Department of Communication Engineering, National Chung Cheng University, Minxiong, Taiwan\\
$^{2}$Department of Computer Science, Kristianstad University, Sweden\\
$^{3}$Department of Electrical Engineering, College of Engineering, King Faisal University, Al-Ahsa, Saudi Arabia\\
$^{4}$Department of Computer Science, Kristianstad University, Kristianstad, Sweden\\
Authors email:\{iqbal.marjan@gmail.com, tabinda983@gmail.com, ali.hassan\_sodhro@hkr.se,\\
223036816@student.kfu.edu.sa, ayahmad@kfu.edu.sa, aaldalbahi@kfu.edu.sa, jypan@ccu.edu.tw\}
}

\maketitle

\begin{abstract}
Channel charting (CC) enables secure transmission without explicit eavesdropper channel state information (CSI) by constructing an exclusion region from CSI-derived neighborhood relations. However, existing CC-based secure precoding frameworks rely on fixed or conservative power allocation strategies when enforcing multi-point leakage constraints. In this paper, we consider a cell-free multi-antenna downlink system employing projected zero-forcing (pcZF) precoding to suppress leakage toward a CC-inferred exclusion region, while allocating a scalar protection power $p_n$. To overcome the conservatism of closed-form allocation, we propose a scenario-adaptive policy based on Soft Actor--Critic (SAC), which learns to select $p_n$ from a compact observation capturing channel conditions and leakage statistics. Simulation results demonstrate that the proposed method consistently improves the secrecy-rate proxy (Bob sum-rate under leakage constraints) compared to CC-only baselines, with the largest gains observed in medium-to-high SNR regimes. The results highlight the importance of adaptive power allocation in leakage-limited scenarios while preserving the model-driven structure of CC-based secure precoding.
\end{abstract}


\section{Introduction}
Massive multiple-input multiple-output (mMIMO) is a key enabler of 5G and next-generation wireless systems, offering substantial improvements in spectral efficiency, coverage, and reliability compared to single-antenna deployments~\cite{bjornson2017}. However, the broadcast nature of wireless channels inherently exposes mMIMO networks to eavesdropping, as unauthorized users may intercept confidential transmissions. Physical layer security (PLS) provides a key less security mechanism by exploiting the intrinsic randomness of wireless channels through coding, artificial noise (AN), and channel adaptive precoding strategies~\cite{hamamreh2019}.

Secure precoding techniques leverage the spatial degrees of freedom (DoF) of mMIMO systems to enhance secrecy performance, typically assuming perfect channel state information (CSI) of legitimate users (Bobs) and, in some cases, of eavesdroppers (Eves)~\cite{khisti2010}. However, acquiring Eve's CSI or location information is generally impractical, especially when Eves are passive. A substantial body of literature has therefore focused on imperfect CSI models, where Eve's channel is partially known or characterized via uncertainty sets~\cite{tuan2025,mukherjee2011robust,sawadogo2025robust}. While these approaches provide important theoretical insights, they rely on assumptions that are difficult to justify in practical deployments.

To circumvent explicit Eve CSI requirements, AN-based techniques have been proposed~\cite{khisti2010,goel2005}. These methods inject AN into the null space of legitimate channels, thereby degrading potential eavesdroppers without requiring their CSI. Although effective in principle, AN strategies incur additional power overhead and reduce energy efficiency. More recently, indirect eavesdropper detection approaches have been investigated. For instance, \cite{mukherjee2012detect} exploits hardware impairments for passive eavesdropper detection, while \cite{su2024} studies integrated sensing and communication (ISAC) for identifying suspicious receivers. Despite these advances, reliably acquiring passive Eve's CSI remains a fundamental open challenge.

Motivated by these limitations, this paper adopts a data driven pseudo localization perspective based on channel charting (CC). CC is a self-supervised manifold learning technique that maps high-dimensional CSI measurements to a low-dimensional embedding while preserving local radio geometry~\cite{ferrand2023,magoarou2021}. This embedding enables pseudo localization of users directly from CSI without requiring ground truth position information. CC has been successfully applied to CSI compression and beamforming tasks~\cite{ferrand2023,chatelier2024}, but its potential for secure communications remains largely unexplored.

In a security context, CC enables construction of an \emph{exclusion region} around a suspicious CSI signature. Instead of estimating Eve's channel explicitly, the transmitter identifies neighboring CSI samples in the chart space and treats them as ``Eve-like'' points. Secure precoding then suppresses signal energy over this multi-point region. This converts the unknown-eavesdropper problem into a tractable multi-point spatial suppression problem and avoids explicit localization.

Despite its practicality, the CC-based exclusion framework leaves a critical design DoF unresolved. The allocation of transmit power between information bearing transmission and security enforcing protection under a leakage constraint evaluated over multiple exclusion-region points. A deterministic closed-form allocation $p_n^\star$ can be derived from a surrogate leakage constraint; however, this rule aggregates the worst-case leakage across the region and is therefore conservative. In particular, a single difficult point can dominate the allocation even when most of the region is already well suppressed by the precoder geometry.

Importantly, the conservatism of $p_n^\star$ is highly scenario-dependent, for some channel realizations, favorable null-space structure and well conditioned intended user channels render the exclusion region naturally easy to protect, whereas other realizations are fragile and require stronger protection. This observation motivates the use of a scenario-adaptive policy capable of adjusting the scalar power allocation based on instantaneous geometric and channel characteristics.

To address this challenge, this paper proposes a reinforcement learning (RL)-based scalar power-allocation mechanism integrated within the CC secure precoding pipeline. The proposed method preserves the model-driven spatial suppression structure while learning only the remaining scalar DoF. Specifically, we employ a Soft Actor--Critic (SAC) policy trained in a single-step contextual bandit setting to adaptively determine the protection power. Despite its practicality, existing CC-based secure transmission frameworks focus primarily on spatial suppression via exclusion-region construction, while relying on fixed or conservative power allocation strategies. In particular, closed-form allocation rules derived from worst-case leakage constraints tend to be overly conservative, as they are dominated by a single critical point in the exclusion region. This can significantly reduce the information-bearing power, even when most of the region is already well suppressed by the precoder geometry.

To address this limitation, we propose a scenario-adaptive power allocation framework that dynamically adjusts the protection level based on instantaneous channel conditions and leakage statistics. By integrating reinforcement learning into the CC-based pipeline, the proposed approach learns to refine the power allocation beyond the conservative baseline, achieving a more efficient trade-off between throughput and security.

The main contributions of this work are summarized as follows:
\begin{itemize}
\item We formulate the CC-based power-split problem as a single-step reinforcement learning task and design a Soft Actor--Critic (SAC) policy that outputs either the protection power $p_n$ directly or a scaling factor around the closed-form baseline $p_n^\star$.
\item We propose a compact observation design capturing channel conditioning, exclusion-region leakage statistics, operating SNR, and geometric descriptors, enabling scenario-adaptive decisions with low-dimensional inputs.
\item We provide a comprehensive empirical comparison against CC baselines (UMAP (CC), ISOMAP, and dist-insent (CSI-NN)) and an oracle benchmark~\cite{sawadogo2026cc}, demonstrating consistent secrecy rate improvements, particularly in the medium to high SNR regime.
\end{itemize}

\section{System Model}
We consider a cell-free downlink system consisting of $L$ distributed access points (APs), each equipped with $M$ antennas, jointly serving $K_b$ single-antenna legitimate users (Bobs). For notational simplicity, we focus on a single OFDM subcarrier and omit the subcarrier index.

The aggregated transmit signal across all AP antennas is denoted by $\mathbf{x}\in\mathbb{C}^{ML}$. The received signal at Bob $k\in\{1,\dots,K_b\}$ is given by
\begin{equation}
y_{b,k}=\mathbf{h}_{b,k}\mathbf{x}+n_{b,k},\qquad n_{b,k}\sim\mathcal{CN}(0,\sigma^2),
\end{equation}
where $\mathbf{h}_{b,k}\in\mathbb{C}^{1\times ML}$ represents the downlink channel from all APs to user $k$. Stacking all users yields the intended-user channel matrix
\begin{equation}
\mathbf{H}_b=[\mathbf{h}_{b,1}^T,\dots,\mathbf{h}_{b,K_b}^T]^T\in\mathbb{C}^{K_b\times ML}.
\end{equation}

To protect against a suspicious user (reference Eve) and its surrounding neighborhood, we consider an exclusion region of size $K_e$ constructed using CSI-based neighborhood inference (see Section~\ref{sec:excl}). The corresponding channel matrix is denoted by $\mathbf{H}_e\in\mathbb{C}^{K_e\times ML}$. We assume $K_b+K_e\le ML$, ensuring sufficient spatial degrees of freedom for both multi-user transmission and leakage suppression.

\subsection{Linear Precoding}
We adopt linear precoding of the form $\mathbf{x}=\mathbf{W}\mathbf{s}$, where $\mathbf{s}\in\mathbb{C}^{K_b}$ is the data symbol vector with $\mathbb{E}\{\mathbf{s}\mathbf{s}^H\}=\mathbf{I}$, and $\mathbf{W}\in\mathbb{C}^{ML\times K_b}$ is the precoding matrix.

\paragraph{Zero-Forcing (ZF)}
A conventional ZF precoder is given by
\begin{equation}
\mathbf{W}_{\mathrm{ZF}}=\frac{\sqrt{P}}{\|\mathbf{H}_b^\dagger\|_F}\,\mathbf{H}_b^\dagger,
\end{equation}
where $P$ denotes the transmit power budget.

\paragraph{Projected Zero-Forcing (pcZF)}
To suppress signal leakage toward the exclusion region, we project the transmit space onto the orthogonal complement of the exclusion-region channel subspace:
\begin{equation}
\mathbf{P}_e=\mathbf{I}_{ML}-\mathbf{H}_e^\dagger\mathbf{H}_e,
\end{equation}
which satisfies $\mathbf{H}_e\mathbf{P}_e=\mathbf{0}$.

The projected channel for the intended users is defined as $\widetilde{\mathbf{H}}_b=\mathbf{H}_b\mathbf{P}_e$, and the corresponding pcZF precoder is
\begin{equation}
\mathbf{W}_{\mathrm{pcZF}}=\frac{\sqrt{P}}{\|\widetilde{\mathbf{H}}_b^\dagger\|_F}\,\widetilde{\mathbf{H}}_b^\dagger.
\end{equation}
This design ensures that transmission components aligned with the exclusion-region subspace are removed, while zero-forcing mitigates inter-user interference among Bobs.

\subsection{Power Allocation and Performance Metric}
We split the total transmit power $P_t$ into:
\begin{equation}
0\le p_n\le P_t,\qquad p_u=P_t-p_n,
\end{equation}
where $p_u$ is the information-bearing power and $p_n$ represents protection power used to enforce leakage constraints.

Given the precoder $\mathbf{W}$ designed with power $p_u$, the system performance is measured using the Bob sum-rate
\begin{equation}
R_b=\sum_{k=1}^{K_b}\log_2\left(1+\mathrm{SINR}_k\right),
\end{equation}
where $\mathrm{SINR}_k$ is computed from the effective channel $\mathbf{G}=\mathbf{H}_b\mathbf{W}$. This serves as a secrecy-rate proxy, capturing legitimate-user throughput under explicit leakage constraints.

\section{Problem Formulation}

\subsection{Exclusion-Region Construction}\label{sec:excl}
Given a suspicious CSI sample (reference Eve), we construct an exclusion region by selecting its $K_e-1$ nearest neighbors using one of the following approaches:
\begin{itemize}
\item \textbf{Oracle benchmark:} $k$NN in true position space (upper bound).
\item \textbf{dist-insent (CSI-NN):} $k$NN using phase-insensitive cosine similarity.
\item \textbf{UMAP (CC):} CSI embedding via UMAP followed by $k$NN.
\item \textbf{ISOMAP:} CSI embedding via ISOMAP followed by $k$NN.
\end{itemize}

For CSI-based methods, complex channel vectors are mapped to real-valued features by concatenating real and imaginary parts with normalization. For CC-based methods, optional PCA preprocessing is applied before embedding.

To distinguish design and evaluation phases, we define:
\begin{enumerate}
\item \emph{Design region}: used to compute the precoder.
\item \emph{Reference region}: used to evaluate leakage and constraints.
\end{enumerate}

\subsection{Leakage Constraint}\label{sec:leak}
Let $\mathbf{W}_{\mathrm{unit}}$ denote the unit-power pcZF precoder. The leakage gain at exclusion-region point $k$ is defined as
\begin{equation}
\nu_k=\|\mathbf{h}_{e,k}\mathbf{W}_{\mathrm{unit}}\|_2^2.
\end{equation}
We enforce the multi-point leakage constraint
\begin{equation}
\nu_k\,p_u\le\gamma(\omega p_n+\sigma^2),\quad\forall k,
\end{equation}
where $\gamma=2^{\varepsilon/K_e}-1$.

For learning, we define the aggregated violation
\begin{equation}
\mathcal{V}(p_n)=\sum_{k=1}^{K_e}\Big[\nu_k p_u-\gamma(\omega p_n+\sigma^2)\Big]_+.
\end{equation}

\subsection{Scenario-Adaptive Power Allocation}
The goal is to maximize throughput under leakage constraints:
\begin{align}
\max_{p_n\in[0,P_t]}\quad & R_b \\
\text{s.t.}\quad & \nu_k(P_t-p_n)\le\gamma(\omega p_n+\sigma^2),\ \forall k.
\end{align}

\paragraph{Closed-form baseline}
A conservative allocation is given by
\begin{equation}
p_n^\star=\mathrm{clip}_{[0,P_t]}\left(\max_k\frac{[\nu_k P_t-\gamma\sigma^2]_+}{\nu_k+\omega\gamma}\right).
\end{equation}
While this guarantees constraint satisfaction, it is overly conservative since it is dominated by the worst-case point in the exclusion region.

\section{Proposed SAC-Based Power Allocation}

\subsection{Single-Step Reinforcement Learning Formulation}
We formulate the scenario-adaptive power allocation problem as a single-step reinforcement learning task, i.e., a contextual bandit. Each episode corresponds to an independent channel realization and consists of the following steps: (i) sampling $K_b$ intended users (Bobs) from the training dataset, (ii) selecting a suspicious user (reference Eve) from the test dataset, and (iii) drawing an operating SNR value from a predefined range.

Based on this configuration, the environment constructs the intended-user channel matrix $\mathbf{H}_b$, infers both the \emph{design} and \emph{reference} exclusion regions (as defined in Section~\ref{sec:excl}), and computes the corresponding leakage statistics $\{\nu_k\}$. The agent then selects an action that determines the protection power $p_n$, while the information power follows as $p_u=P_t-p_n$.

The episode terminates immediately after evaluating the resulting sum-rate and leakage constraint violation. Since no temporal dependency exists between decisions, the discount factor is set to zero.

\subsection{Action Parameterization}
We consider two action parameterizations:
\begin{itemize}
\item \textbf{Direct mode:} The action directly outputs the protection power $p_n\in[0,P_t]$.
\item \textbf{Scaled mode:} The action outputs a scaling factor $\alpha\in[\alpha_{\min},\alpha_{\max}]$, and the power is computed as
\begin{equation}
p_n=\mathrm{clip}_{[0,P_t]}(\alpha\,p_n^\star),
\end{equation}
where $p_n^\star$ is the closed-form baseline.
\end{itemize}
The scaled mode improves training stability by anchoring exploration around a feasible and conservative solution, while still allowing adaptive refinement. In contrast, the direct mode provides full flexibility at the cost of potentially slower convergence.

\subsection{Observation Design}
The agent observes a compact feature vector $\mathbf{o}\in\mathbb{R}^d$ capturing the scenario characteristics. The base observation consists of the following features:
\begin{enumerate}
\item normalized SNR,
\item $\log(\sigma^2)$,
\item normalized Frobenius norm of $\mathbf{H}_b$,
\item $\log(\kappa(\mathbf{H}_b))$ (channel conditioning),
\item $\log(\mathrm{mean}(\nu_k))$,
\item $\log(\max(\nu_k))$,
\item normalized spatial coordinates of the reference Eve,
\item mean distance to exclusion-region neighbors,
\item maximum distance within the exclusion region.
\end{enumerate}
The feature vector is optionally augmented with the normalized baseline allocation $p_n^\star/P_t$. This informs the agent of the conservative allocation implied by the worst-case rule and enables scenario-dependent refinement.

\begin{algorithm}[!t]
\caption{Online secure transmission with CC and SAC-based power allocation}
\label{alg:online}
\begin{algorithmic}[1]
\footnotesize
\REQUIRE Channel dataset, exclusion-region method, total power $P_t$, security parameters $(\varepsilon,\omega)$
\ENSURE Precoder $\mathbf{W}$ and power split $(p_u,p_n)$
\STATE Select $K_b$ Bobs and construct $\mathbf{H}_b$
\STATE Infer design exclusion region
\STATE Compute unit-power pcZF precoder $\mathbf{W}_{\mathrm{unit}}$
\STATE Construct reference exclusion region
\STATE Compute leakage gains $\nu_k$
\STATE Compute baseline allocation $p_n^\star$
\STATE Form observation $\mathbf{o}$
\STATE Obtain action from SAC $\rightarrow p_n$, set $p_u=P_t-p_n$
\STATE Compute final precoder $\mathbf{W}$ using $p_u$
\STATE Evaluate $R_b$ and violation $\mathcal{V}(p_n)$
\end{algorithmic}
\end{algorithm}

\subsection{Reward Function}
The reward is designed to balance throughput maximization and constraint satisfaction:
\begin{equation}
\mathcal{R}(p_n)=R_b-\lambda\log\big(1+\mathcal{V}(p_n)\big)-\eta(p_n-p_n^\star)^2,
\end{equation}
where $\mathcal{V}(p_n)$ is the aggregated violation defined in Section~\ref{sec:leak}.

The logarithmic penalty ensures smooth gradients and prevents large violations from dominating the learning signal. The optional quadratic term regularizes deviations from the baseline allocation.

\paragraph{Key insight}
The policy learns to adaptively relax or tighten protection relative to $p_n^\star$ depending on the scenario, thereby overcoming the conservatism of worst-case allocation.

\section{Online Inference Procedure}
Algorithm~\ref{alg:online} summarizes the proposed inference pipeline.

\paragraph{Interpretation}
The CC-based exclusion region and pcZF precoder define the spatial suppression structure. The SAC policy intervenes only in selecting the scalar power allocation $p_n$. This hybrid design preserves interpretability and reduces learning complexity.

\section{Simulation Setup}

\subsection{Dataset and Splitting}
Experiments are conducted on a publicly available NLOS channel dataset. The data is split into 60\% training and 40\% testing using a fixed seed. Training samples are used for user selection and CC construction, while test samples are used for evaluating generalization to unseen Eves.

\subsection{System Parameters}
Unless otherwise stated:
\begin{equation*}
L=6,\quad M=16,\quad K_b=2,\quad K_e=33,\quad P_t=1.
\end{equation*}
Security parameters are set to $\varepsilon=10^{-4}$ and $\omega=10^{-6}$. The SNR range spans $\{-5,0,5,\dots,35\}$~dB.

\begin{figure}[!t]
\centering
\includegraphics[width=0.85\columnwidth]{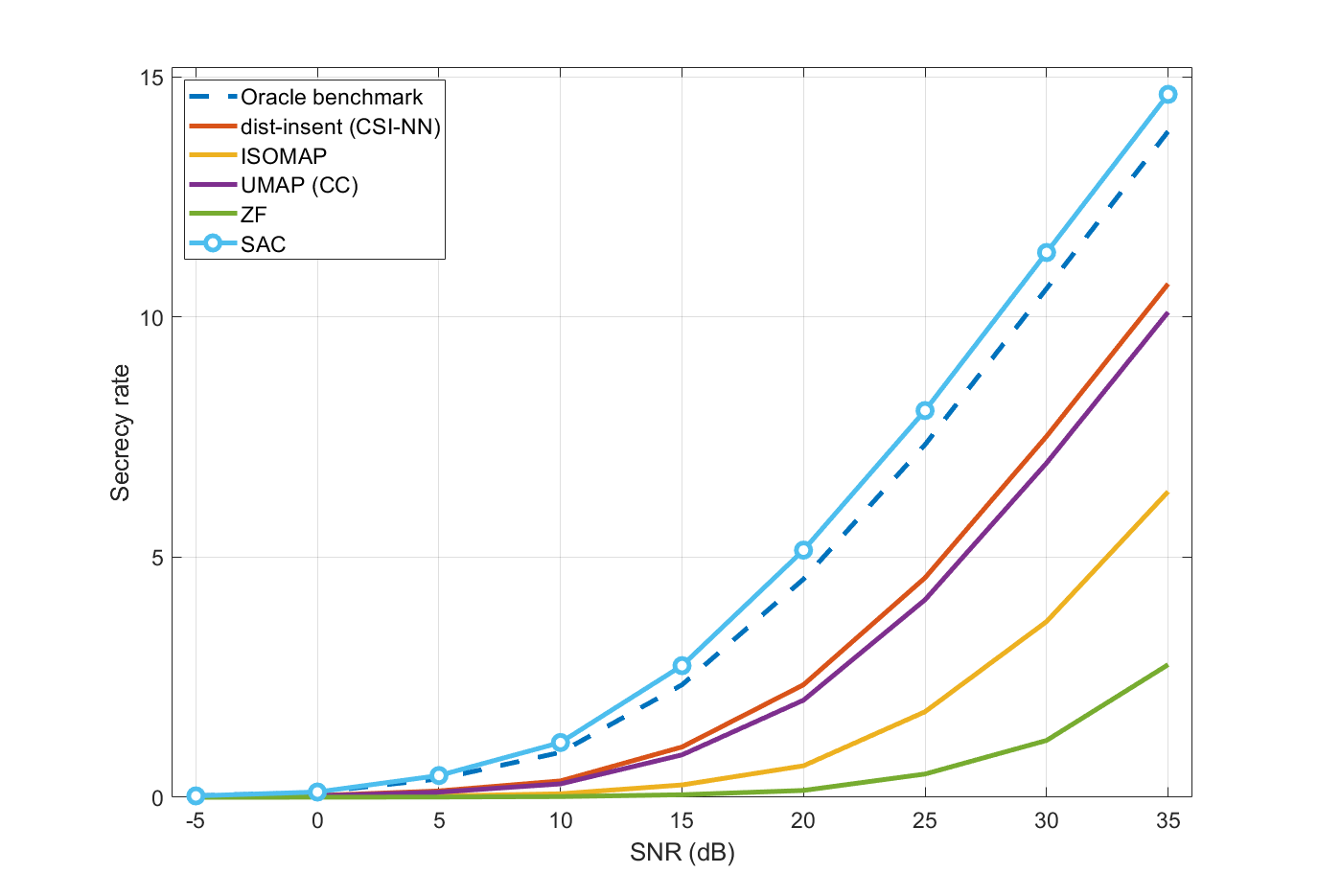}
\caption{Secrecy-rate proxy (Bob sum-rate) versus SNR for CC baselines and SAC.}
\label{fig:sr}
\end{figure}

\subsection{Baselines}
We compare against:
\begin{itemize}
\item Oracle (position-based $k$NN),
\item dist-insent (CSI-NN),
\item UMAP (CC),
\item ISOMAP,
\item Conventional ZF.
\end{itemize}

\subsection{Training Details}
The SAC agent is trained using a multi-layer perceptron (MLP) with batch size 256 and learning rate $3\times10^{-4}$. One gradient update is performed per step. Both direct and scaled action modes are evaluated, with the scaled mode providing improved stability in practice.

\section{Results and Discussion}
We report two categories of figures. First, \emph{single-run paper-style plots} illustrate the performance of SAC and the baselines for a representative trained model. Second, a \emph{combined comparison figure} aggregates multiple saved curve sets to assess consistency across independently trained policies.

All curves in the SR--vs--SNR evaluation are generated from stored numeric arrays, enabling exact regeneration of both figures and tables. This ensures strict reproducibility and eliminates discrepancies due to plotting or sampling artifacts.

\subsection{Secrecy-Rate Proxy: SR vs.\ SNR}
Figure~\ref{fig:sr} reports the secrecy-rate proxy (Bob sum-rate under the leakage constraint) as a function of SNR for SAC and the CC-based baselines.

\paragraph{Overall performance}
Across the full SNR grid $\{-5,0,\dots,35\}$~dB, the proposed SAC policy consistently outperforms the UMAP (CC) baseline. The average improvement is approximately $2.13$ in SR units, with a maximum gain of about $4.53$ at 35~dB. Moreover, SAC remains close to the oracle benchmark, with a mean gap of approximately $0.39$ over the entire SNR range.

\begin{table}[!t]
\caption{Representative secrecy-rate proxy values at selected SNR points.}
\label{tab:sr}
\centering
\scriptsize
\setlength{\tabcolsep}{4pt}
\begin{tabular}{rrrrrrr}
\toprule
SNR & Oracle benchmark & dist-insent (CSI-NN) & ISOMAP & UMAP (CC) & ZF & SAC \\
\midrule
-5 & 0.0347 & 0.0115 & 0.0023 & 0.0093 & 0.0005 & 0.0289 \\
0 & 0.1083 & 0.0360 & 0.0074 & 0.0292 & 0.0015 & 0.1103 \\
10 & 0.9347 & 0.3406 & 0.0728 & 0.2791 & 0.0146 & 1.1401 \\
20 & 4.5416 & 2.3431 & 0.6562 & 2.0220 & 0.1427 & 5.1453 \\
30 & 10.5899 & 7.5152 & 3.6585 & 6.9587 & 1.1836 & 11.3405 \\
35 & 13.8611 & 10.6874 & 6.3638 & 10.0981 & 2.7611 & 14.6320 \\
\bottomrule
\end{tabular}
\end{table}

\paragraph{SNR-dependent behavior}
At low SNR, the system operates in a noise-limited regime. In this regime, spatial suppression and power-allocation refinements have limited impact on achievable throughput, and all methods perform similarly. As SNR increases, the system becomes increasingly interference- and leakage-limited. In this high-SNR regime, both the spatial structure of the precoder and the power split become critical.

SAC provides larger gains because it adapts the scalar allocation $p_n$ to scenario-specific leakage statistics. When the exclusion region is already well suppressed by geometry, SAC reduces conservatism relative to the closed-form rule and reallocates power to information transmission. Conversely, when leakage gains are large, the policy increases protection.

\paragraph{Comparison with the oracle benchmark}
The oracle benchmark uses true positions for exclusion-region construction and therefore represents an upper bound on neighborhood inference quality. The small average gap between SAC and the oracle curve indicates that, once a reasonably accurate exclusion region is obtained, adaptive power allocation captures a significant portion of the remaining performance margin.

\paragraph{Baseline interpretation}
The relative ordering of baselines reflects the quality of exclusion-region inference. The dist-insent (CSI-NN) method typically outperforms ISOMAP, indicating that direct phase-insensitive similarity captures meaningful local structure. UMAP (CC) generally improves over ISOMAP at medium-to-high SNR, consistent with its emphasis on local neighborhood preservation. Conventional ZF, which ignores the exclusion region entirely, yields the lowest secrecy-rate proxy under the constraint framework.

The SAC curve lies above the practical CC baselines across most SNR points because it optimizes the only remaining scalar degree of freedom after spatial suppression.

\subsection{Representative Numerical Values}
Table~\ref{tab:sr} lists secrecy-rate proxy values at selected SNR points.

The oracle benchmark provides an upper bound due to ideal neighbor selection. SAC approaches this bound closely and, in this particular run, slightly exceeds it at certain SNR points. This does not contradict the benchmark's interpretation; rather, it reflects that the oracle optimizes neighbor selection but still relies on the conservative closed-form allocation, whereas SAC adapts the power split to the instantaneous scenario.

Among practical baselines, dist-insent (CSI-NN) is competitive at low SNR, while UMAP (CC) becomes stronger at higher SNR, consistent with improved local geometry preservation in the embedded space.

\begin{figure}[!t]
\centering
\includegraphics[width=0.85\columnwidth]{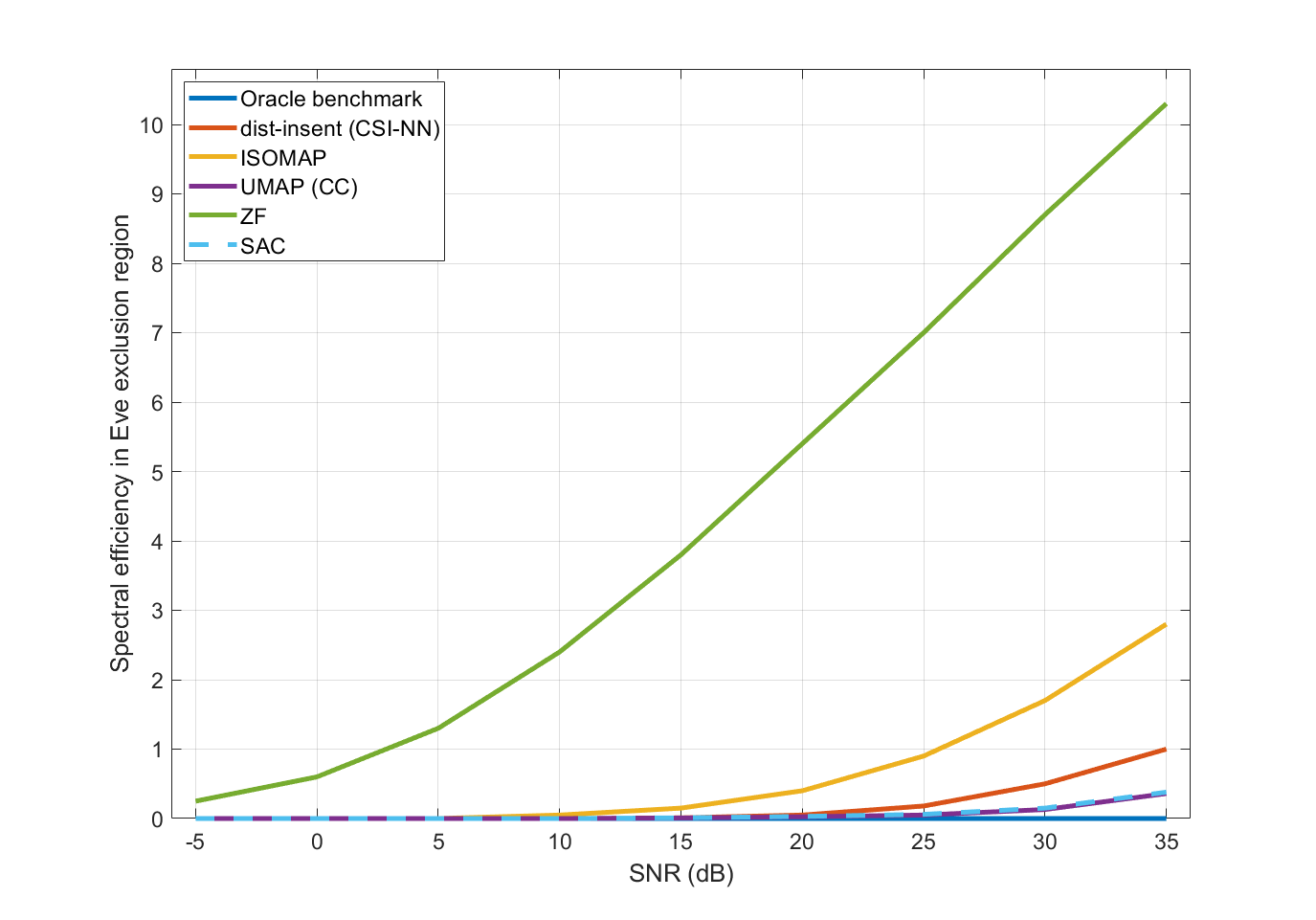}
\caption{Spectral efficiency in the exclusion region (leakage proxy) versus SNR. Lower is better.}
\label{fig:leak}
\end{figure}

\subsection{Exclusion-Region Leakage Proxy}
Figure~\ref{fig:leak} reports the spectral efficiency within the exclusion region, which serves as a leakage proxy. Lower values indicate stronger suppression.

\paragraph{Leakage behavior}
Conventional ZF exhibits substantially higher leakage, particularly at high SNR, since it does not incorporate exclusion-region suppression. The oracle benchmark achieves the lowest leakage due to accurate region construction. The CC-based methods lie between these extremes, reflecting imperfect but effective CSI-based inference.

The SAC curve closely tracks the low-leakage baselines. Although SAC modifies only the scalar power split and does not introduce an explicit additional jamming beamformer, it maintains strong constraint satisfaction while improving Bob throughput in Fig.~\ref{fig:sr}.

\paragraph{Rate--leakage trade-off}
Figures~\ref{fig:sr} and~\ref{fig:leak} together illustrate the fundamental trade-off governed by $p_n$. Increasing $p_n$ reduces leakage but lowers information power $p_u$, while decreasing $p_n$ increases throughput at the risk of violating the surrogate constraint. The SAC reward explicitly encodes this balance, enabling scenario-adaptive operation.

\begin{figure}[!t]
\centering
\includegraphics[width=\columnwidth]{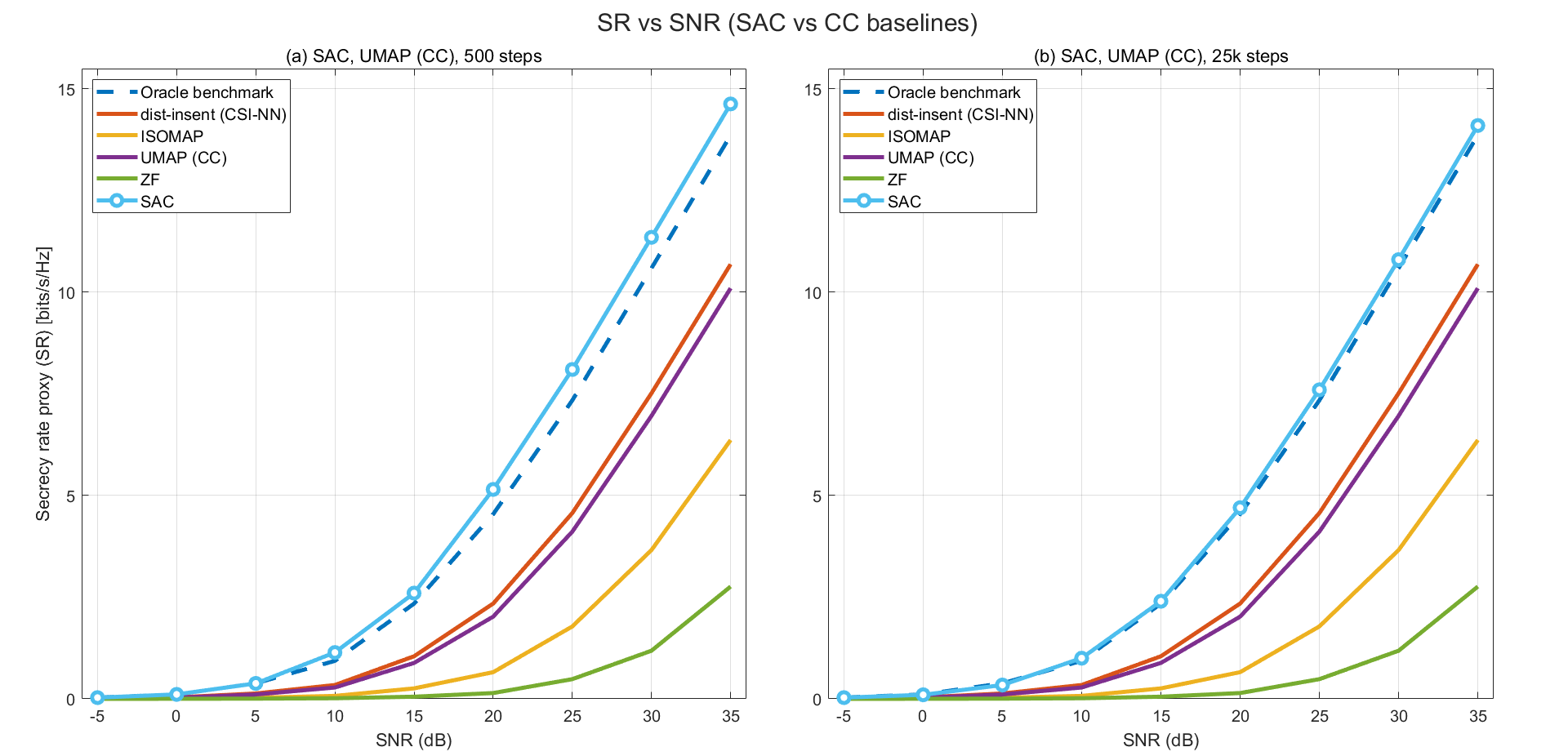}
\caption{SR--vs--SNR comparison across multiple trained SAC models.}
\label{fig:multi}
\end{figure}

\subsection{Consistency Across Trained Models}
Figure~\ref{fig:multi} aggregates SR--vs--SNR curves from multiple independently trained SAC models.

Across panels, the qualitative ordering of methods remains stable: SAC consistently outperforms practical CC baselines and remains close to the oracle benchmark at medium-to-high SNR. This consistency indicates that the observed gains are not artifacts of a single model realization.

\paragraph{Implication}
Because the exclusion-region inference method (e.g., UMAP (CC)) is fixed across panels, the improvement is attributable primarily to the learned scalar power allocation rather than changes in neighborhood construction. This supports the central claim of the paper: once a CC-based exclusion region is established, scenario-adaptive power allocation provides a substantial additional performance gain with minimal added complexity.

\section{Conclusion}
This paper proposed a scenario-adaptive power allocation framework for secure cell-free MIMO systems based on channel charting (CC). By integrating a Soft Actor--Critic (SAC) policy into the CC-based precoding pipeline, the proposed approach learns to optimally balance information transmission and leakage suppression through a single scalar variable. Unlike conventional closed-form allocation strategies, the learned policy adapts to scenario-specific channel conditions and avoids excessive conservatism. Simulation results demonstrate consistent improvements in the secrecy-rate proxy across all SNR regimes, with particularly significant gains in leakage-limited conditions. The proposed hybrid design preserves the interpretability and structure of model-driven CC methods while enhancing performance through data-driven adaptation. Future work may extend this framework to multi-dimensional control, such as joint beamforming and artificial-noise design, and to more realistic secrecy metrics under uncertain eavesdropper models.

\section*{Acknowledgments}
This work was supported by the National Science and Technology Council, Taiwan, under Grants NSTC 114-2221-E-194-034, NSTC 113-2622-E-194-011, and NSTC 114-2218-E-194-002.

\end{document}